\documentclass[conference]{IEEEtran}
\IEEEoverridecommandlockouts
\usepackage{cite}
\usepackage{amsmath,amssymb,amsfonts}
\usepackage{algorithmic}
\usepackage{graphicx}
\usepackage{textcomp}
\usepackage{xcolor}
\usepackage[normalem]{ulem} 
\usepackage[hidelinks]{hyperref}

\def\BibTeX{{\rm B\kern-.05em{\sc i\kern-.025em b}\kern-.08em
    T\kern-.1667em\lower.7ex\hbox{E}\kern-.125emX}}
\begin{document}

\title{Experimental Study of End-to-End (E2E) Performance for Multi-Vendor 5G Open RAN Systems in Indoor and Outdoor Urban Environments\\
\thanks{This work was supported by the Department for Science, Innovation and Technology (DSIT) and the 6G-LEADER project, which is funded through the Smart Networks and Services Joint Undertaking (SNS JU) under the European Union’s Horizon Europe research and innovation programme (Grant Agreement No. 101192080).}
}

\author{\IEEEauthorblockN{Farhad Mehran, Charles Turyagyenda, and Dritan Kaleshi}
\IEEEauthorblockA{\textit{Digital Catapult}\\
London, UK\\
\{farhad.mehran,\,charles.turyagyenda,\,dritan.kaleshi\}@digicatapult.org.uk}
}

\maketitle

\AddToHookNext{shipout/foreground}{%
  \put(0,\dimexpr 18pt-\paperheight\relax){%
    \makebox[\paperwidth][c]{%
      \parbox[b]{\textwidth}{%
        \normalfont\footnotesize\centering
        \urlstyle{same}
        Authors' accepted manuscript. Published in the
        \emph{2026 IEEE 103rd Vehicular Technology Conference (VTC2026-Spring)},
        Nice, France, pp.~1--5.\par
        Published version:
        \url{https://doi.org/10.1109/VTC2026-Spring68026.2026.11757295}\par
        \smallskip
        \textcopyright~2026 IEEE. Personal use of this material is permitted.
        Permission from IEEE must be obtained for all other uses, in any current
        or future media, including reprinting/republishing this material for
        advertising or promotional purposes, creating new collective works,
        for resale or redistribution to servers or lists, or reuse of any
        copyrighted component of this work in other works.\par
      }%
    }%
  }%
}

\begin{abstract}
Open Radio Access Network (Open RAN) is gaining prominence as a revolutionary architecture and shaping the evolution of next-generation wireless cellular systems. However, the End-to-End (E2E) performance for multi-vendor Open RAN solutions has not been extensively  studied and presented in available literature. In this paper, we share the results of our latest endeavours for conducting performance assessment of multi-vendor 5G Open RAN systems in commercially neutral indoor and outdoor testbeds within Digital Catapult Open Network Labs. The field trials were run using a sandbox testbed deployed in central London to replicate the dynamics of Micro and Macro private 5G networks. The experimental evaluations confirmed that the multi-vendor systems could successfully serve up to 509 UEs, demonstrated promising throughput gains in outdoor urban areas that reached up to 85\% of the theoretical maximum values, and maintained reasonable performance even when the radio propagation conditions were not favourable.    
\end{abstract}


\section{Introduction}
Open RAN is reshaping the telecommunications landscape by creating multi-vendor networks that facilitate AI/ML-driven closed-loop control for system reconfigurations and optimisations \cite{Survey}. This is enabled by disaggregating and virtualising RAN functions that are interconnected via open interfaces. It is expected that Open RAN will account for over 25\% of worldwide RAN market by 2028 \cite{Dell}, with estimated 1.3 million Open RAN cells deployed for public 5G by 2030 \cite{Rethink}. Still, there are serious concerns about real-world deployment of Open RAN systems in terms of performance maturity, integration and interoperability challenges, operational and life-cycle management complexities, and security and reliability. 

One of these key challenges is the performance parity of Open RAN compared with the traditional monolithic solutions in terms of network Key Performance Indicators (KPIs) \cite{gsmaparity,dsitparity}. Among the network KPIs, throughput performance is the most important KPI for several use cases, namely for the 5G enhanced Mobile Broadband (eMBB) and the future 6G Extended Reality (XR) applications \cite{5Gapplication,6Gapplication}. There are a number of experimental evaluations ran to assess the maturity of Open RAN systems in terms of achievable throughput e.g. Vodafone and Nokia reported mobile data download speeds of up to 1.1 Gbps and 160 Mbps uplink from a live 5G Standalone (5G SA) test network \cite{vodafone}. However, the majority of existing experimental evaluations were not executed within commercially neutral testbeds, and therefore their results primarily reflect the performance of specific operator- or vendor-controlled deployments.   

In this paper, we share the latest findings and lessons learned as a result of carrying out E2E performance evaluations of multi-vendor Open RAN systems that were recently integrated in Digital Catapult's commercially neutral Open Network Labs testbed. It is the UK’s first Open Testing and Integration Center (OTIC), and hosted the collaborative integration, interoperability, and E2E performance assessment of 71 products from 26 Open RAN international vendors \cite{sonic}. In this paper, we: 
\begin{itemize}
    \item Provide guidelines for assessing the E2E functionality and scalability for Open RAN systems in accordance with the O-RAN Technical Integration Focus Group (TIFG) specifications \cite{tifg} prior to live network deployment, 
    \item Present the results of Over-The-Air (OTA) performance evaluations conducted in indoor and outdoor environments, and benchmark the results against the theoretical maximum values derived from 3GPP TS 38.306 specifications \cite{3GPPtheory}, and
    \item Share insights into the E2E performance of Open RAN systems in outdoor urban environments under varying radio conditions, ranging from Excellent to Poor.    
\end{itemize}


\section{Open RAN Testbed Setup}
\subsection{O-RAN Architecture}
For the 5G Open RAN system designed based on split option 7-2x \cite{oranarch}, the gNB is disaggregated into the O-RAN Central Unit (O-CU), Distributed Unit (O-DU), and Radio Unit (O-RU), each of which host different parts of the 5G NR protocol stack as specified in O-RAN specifications \cite{oranarch}.   

\subsection{Interoperability Assessment}
Before running E2E performance evaluations, the interoperability between the pairs of RAN components was verified. For this purpose, the test cases were mostly taken from O-RAN Working Group 3 (WG3), WG4, WG5, and WG8 specifications \cite{oranspec} for verification of Open Fronthaul, Midhaul (F1), E2, and A1 interfaces, and also from 3GPP specifications for different purposes e.g. for verification of NG setup procedure between O-CU and 5G Core (5GC) as specified within 3GPP TS 38.413 \cite{3GPPTS38413}. The details on related interoperability assessments for Open Fronthaul and E2 interfaces, including the test cases and lessons learned are provided in our publications in \cite{ew2025}\,and\cite{ieeeaccess}. 


\subsection{Indoor Testbed}
\label{subsec:indoorsetup}

\begin{figure}[t]
\centerline{\includegraphics[scale=0.44]{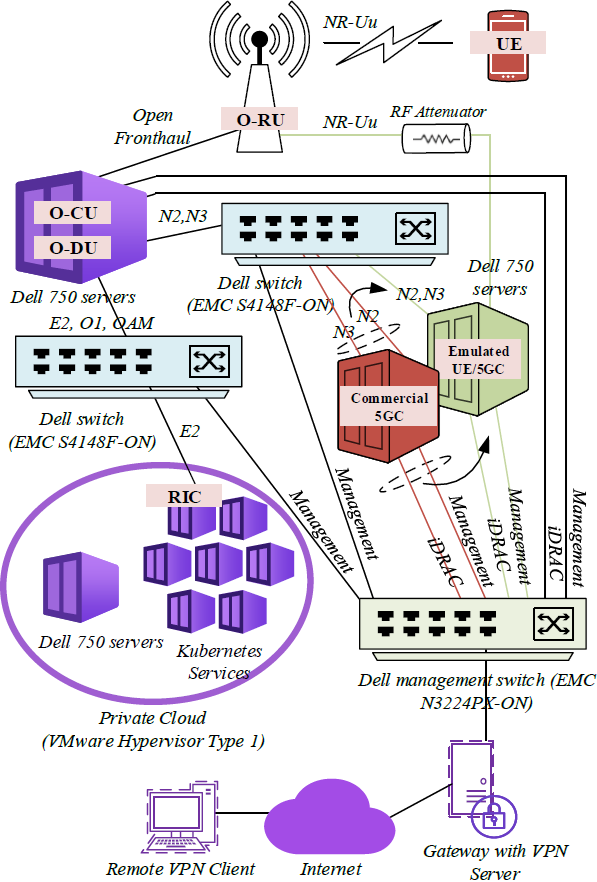}}
\caption{High-level architecture for an instance of Open RAN system deployed
in indoor testbed. Two setups were used: cabled with emulated 5GC/UE(s), and OTA with commercial 5GC/UE(s).}
\label{HLD}
\end{figure}

\begin{figure*}[t]
\centerline{\includegraphics[scale=0.25]{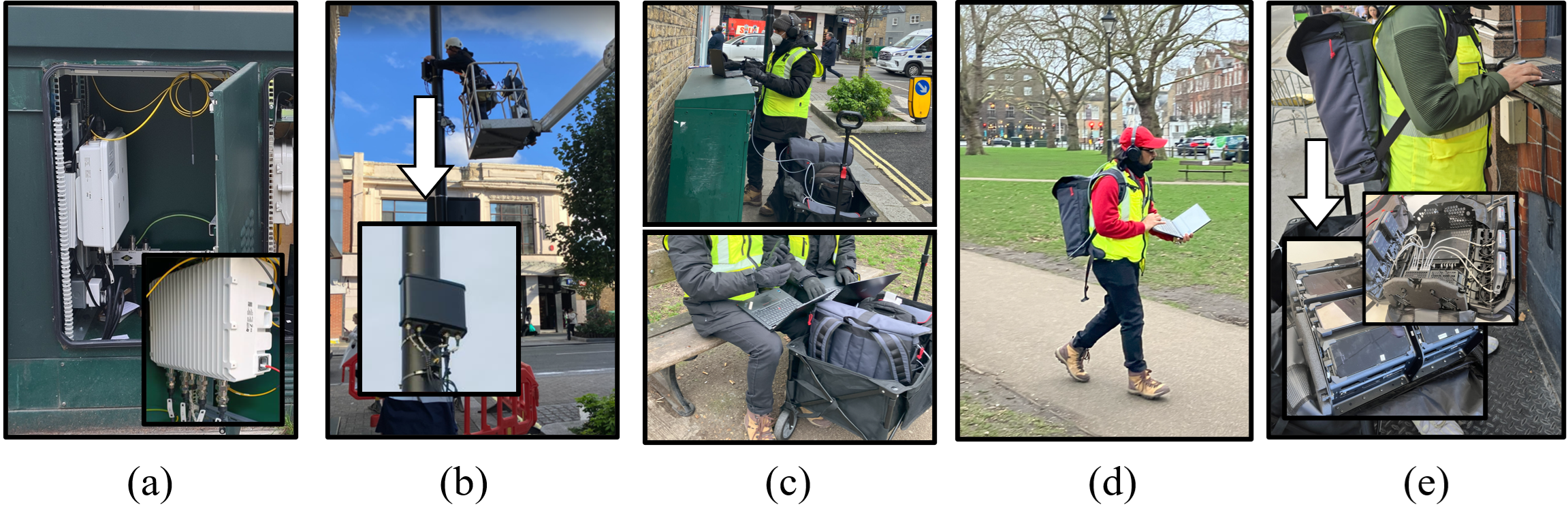}}
\caption{Field trials in central London (Hammersmith and Fulham): a) O-RU located in street cabinet, b) installation of an external antenna on a lamp post, c) configuring the system setup, d) field measurements, e) Keysight Nemo Backpack with 12 UEs.}
\label{outdoorsite}
\end{figure*}

\begin{figure}[ht!] \centerline{\includegraphics[scale=0.285]
{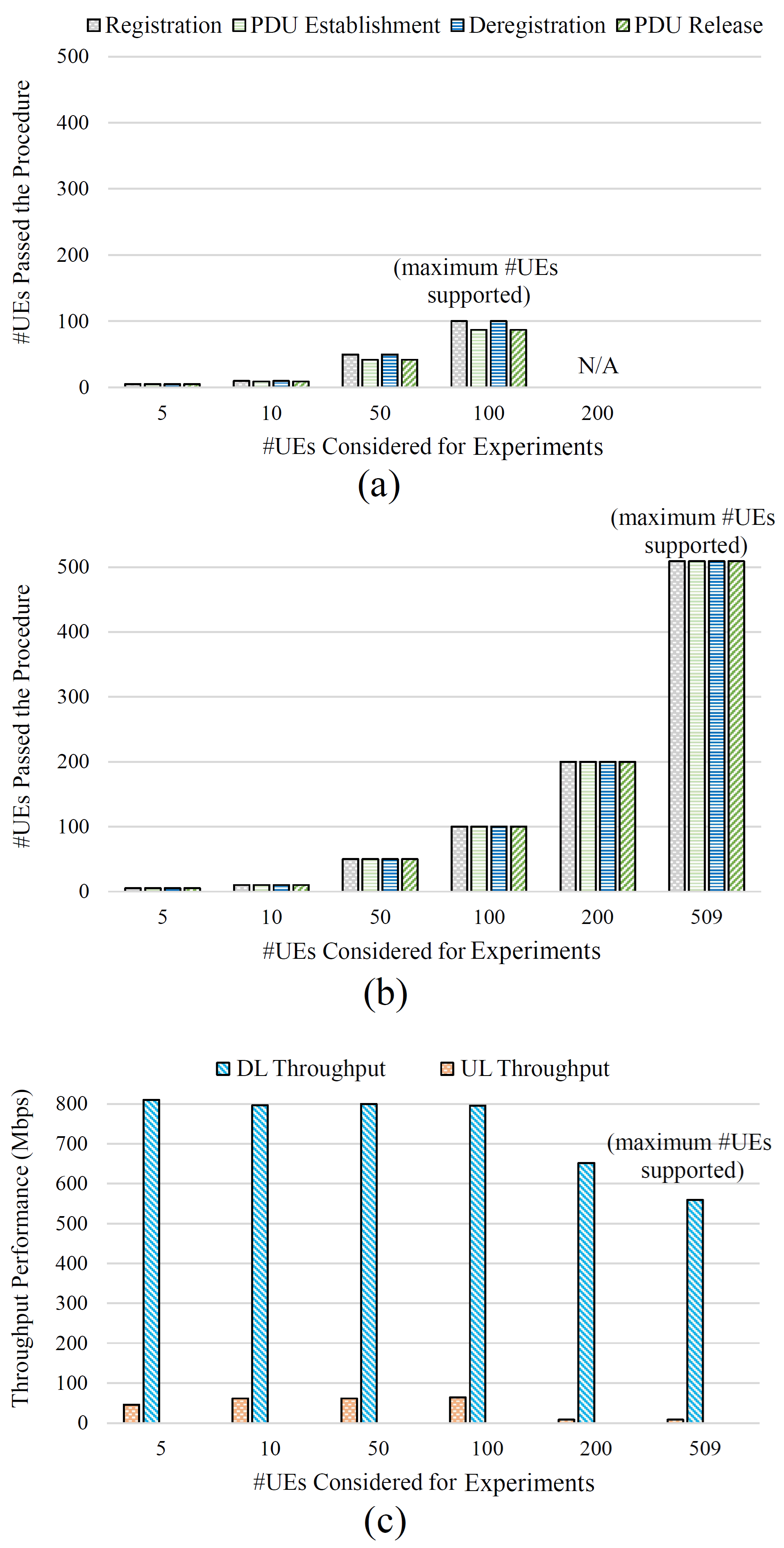}}
\caption{Scalability experiments for varying number of UEs in cabled (indoor) environment: (a)-(b) E2E functional tests for the two distinct Open RAN systems, (c) DL and UL throughput evaluations for the second system.}
\label{indoor}
\end{figure}

Fig. \ref{HLD} presents the hardware infrastructure for an instance of Open RAN system that was deployed within the indoor testbed, which was composed of Dell R750 servers for deploying O-DU, O-CU, Near-Real-Time RAN Intelligent Controller (Near-RT RIC), and 5GC units, and network switches to interconnect the components. Depending on the specific requirements, specific hardware components were also used. For example, hardware accelerator
card (e.g. ACC 100 \cite {ACC100}) was employed to assist the Physical Layer computations (i.e. Low-Density Parity-Check (LDPC) coding) at the O-DU; internal timing card was installed within the O-DU (e.g. Intel Ethernet Network Adaptor E810-XXVDA4T \cite{E810}) to generate Precision Time Protocol (PTP) synchronisation signal, which was acting as
a Grandmaster for providing timing functionality to the O-RU when synchronisation topology was based on O-RAN Lower-Layer Split (LLS) Configuration 1 (LLS-C1); also, Fronthaul switch was employed (e.g. Fibrolan \cite{Fibrolan}) for
distributing the network timing towards the O-RU and O-DU to support O-RAN LLS
Configuration 3 (LLS-C3) topology.

Two setups were employed within the indoor testbed. The first setup was designed for cabled tests, using the VIAVI E500 UE emulator and TeraVM Core emulator platforms \cite{viavi}. The second setup was intended for OTA tests, utilising a real commercial-grade UE and 5GC. Using emulated 5GC/UE(s) provide several advantages for performance assessment of Open RAN technologies as it allows to design, run, and analyse various advanced scenarios such as scalability test cases and different UE mobility profiles. It also enables repeatability to assess the readiness and status of implementation at different stages of developments. 
The setup was reconfigurable for switching between the emulated 5GC/UE(s) and commercial 5GC/UE for running the related test cases. For switching between these units, it was required to rearrange the connections to the network switches (for N2 and N3 interfaces and also for the connections towards management switch) and also reconfigure a number of parameters within the O-CU, namely gNB ID and AMF IP address.

For the performance evaluations in indoor testbed, the frequency of operation was within N78 band (centre frequency of 3350.01 MHz and Absolute Radio Frequency Channel Number (ARFCN) of 623334, with 100 MHz bandwidth and 30 kHz Subcarrier Spacing (SCS)). Unless stated otherwise, the evaluated throughput was based on using 4T4R Multiple-Input Multiple-Output (MIMO) configuration for Downlink (DL) and Single-Input Single-Output (SISO) configuration for Uplink (UL). Also, UDP traffic was used when the testbed employed emulated 5GC/UE(s), whereas TCP traffic was used with the commercial 5GC and UE.

\subsection{Outdoor Testbed}
\label{subsec:outdoorsetup}
Digital Catapult established an independent commercially neutral 5G SA outdoor field testing site for Open RAN technology in central London (Hammersmith and Fulham), providing 1.5km of outdoor urban coverage that closely mirrors 5G outdoor commercial deployments and replicates the dynamics of Micro and Macro private 5G networks \cite{sonic}. The overall high-level architecture for this testbed follows the same principles as in the case of indoor site (e.g. using Commercial Off-The-Shelf (COTS) servers) but with the different network setup and topology i.e. the O-RUs were deployed within street cabinets (Fig. \ref{outdoorsite}\,(a)) and connected via feeder cables to the external antennas on the lamp posts (Fig. \ref{outdoorsite}\,(b)). The O-DUs and O-CUs were deployed locally within COTS servers (Fulham and Parsons Green Telephone Exchange), that were connected back to commercial 5GC deployed in Digital Catapult office (Euston) via 10 Gbps link. 

Before deployment of systems in outdoor testbed, they were integrated in the lab to verify the interoperability, ensure the integration of 5G NR stack, and address the developmental efforts needed. Still, undertaking the performance assessment based on different setups (i.e. staging in the lab and field deployments) required specific adjustments within the individual Open RAN components. For example, for the integration of an instance of Open RAN system at the staging phase, although UE could detect the Synchronisation Signal Block (SSB) and decode the Master Information Block (MIB) and System Information Block 1 (SIB1), it was not able to attach to the network due to Block Error Rate (BLER) of 100\% on UL. To resolve this issue, several adjustments within O-DU SIB1 were required because the default profile was not configured for a short-range transmission in the lab and was configured for the deployment within outdoor network.

In this case, adjustments within three parameters enabled successful UE registration and completion of E2E integration. These parameters were: 1) \textit{preambleReceivedTargetPower} field that is defined within the \textit{RACH-ConfigGeneric} IE \cite{38.331}, and specifies the target received power at the gNB for the Random Access Channel (RACH) preamble transmitted by the UE, 2) \textit{p0-NominalWithGrant} field that is specified within the \textit{PUSCH-ConfigCommon} IE \cite{38.331}, and defines the nominal value of the open-loop power control parameter \textit{(P0)} for Physical Uplink Shared Channel (PUSCH) with grant (except \textit{Msg3}, i.e. the third message of the random access procedure), and 3) \textit{p0-nominal} field that is configured within the \textit{PUCCH-ConfigCommon} IE \cite{38.331}, and defines the nominal value of the \textit{P0} parameter for Physical Uplink Control Channel (PUCCH). For the lab staging, the values were set to \textit{preambleReceivedTargetPower=\,-100\,dBm}, \textit{p0-NominalWithGrant=\,-96\,dBm}, and \textit{p0-nominal=\,-96\,dBm}, which enabled successful E2E integration; following completion of staging phase, the SIB1 profile was configured for deployment and operation in outdoor testbed using \textit{-60}, \textit{-56}, and \textit{-56\,dBm} for these parameters, respectively. 

For measurement campaigns (Fig.\ref{outdoorsite}\,(c) and (d)), the E2E TCP throughput evaluations were based on using Keysight Nemo Backpack, which is a modular benchmarking solution for measuring network KPIs within 5G networks. It was comprised of 12 commercial UEs for these field trials (Fig.\,\ref{outdoorsite}\,(e)). For the field trials, the frequency of operation was within N77 band (centre frequency of 3,855 MHz and ARFCN 657000) with 100 MHz bandwidth and 30 kHz SCS, and using 4T4R MIMO (for DL) and SISO (for UL).

\section{Experimental Evaluations: Results and Lessons Learned}
\label{subsec:results}
The results of functional and performance evaluations of the Open RAN systems are presented in this section. 
The test cases for reporting of the results were taken from O-RAN TIFG specifications \cite{tifg}. For benchmarking of the measured throughput performance, the comparison is made against the theoretical maximum values calculated according to the 3GPP TS 38.306 specification \cite{3GPPtheory}.

\subsection{Performance Evaluations in Indoor Environment}
\label{subsec:indoorresults}
This section presents the results of E2E performance evaluations in indoor environment with the setup described in Section \ref{subsec:indoorsetup}. Fig. \ref{indoor} (a)-(b) present the test results for E2E functional procedures for two distinct Open RAN systems with varying number of UEs, i.e. 5, 10, 50, 100, 200, and finally the maximum number of UEs that each system can support. These scalability experiments were performed using emulated Core/UEs. For the first system (Fig. \ref{indoor} (a)), not all the registered UEs could establish Protocol Data Unit (PDU) sessions, e.g. although the registration for all 100 UEs was successful, the PDU session establishment was failed for 13 UEs and stable PDU sessions were established for 87 UEs. After root-cause analysis, it was found that this was caused due to lack of orthogonality in allocated time/frequency resources between the SSB and control-plane messages. These experiments significantly paved the way towards improving maturity of Open RAN products by addressing such developments needed.

For the other instance of Open RAN system (Fig. \ref{indoor} (b)), the scalability experiments not only presented that the Open RAN system could accommodate a much higher number of UEs, but also confirmed stable functionality of E2E procedures. In this case, up to 509 UEs could successfully establish and maintain PDU sessions. For this system, the UL and DL throughput performance is shown in Fig. \ref{indoor}(c). For these experiments, the frame structure used was DDDDDDDSUU, and DL and UL transmissions were based on 2T2R MIMO and SISO configurations, respectively. As can be seen, while it exhibited consistent DL throughput that was within 89\% of the theoretical maximum value for multi-UE cases of up to 100, this throughput gain was degraded for higher number of UEs and reached 62\% of the theoretical maximum value for 509 UE test case. For UL, the throughput remained within 45-64\% of maximum value for test cases with 100 UEs (or lower), but it dropped significantly for higher number of UEs. These results suggested that although this system could accommodate a large number of UEs, further optimisations were required to facilitate DL-centric bandwidth-intensive applications for vast number of UEs. Still, this could support various UL-centric applications that only require sporadic transmission of small amount of data e.g. sensor measurements.

\begin{figure}[t]
\centerline{\includegraphics[scale=0.31]{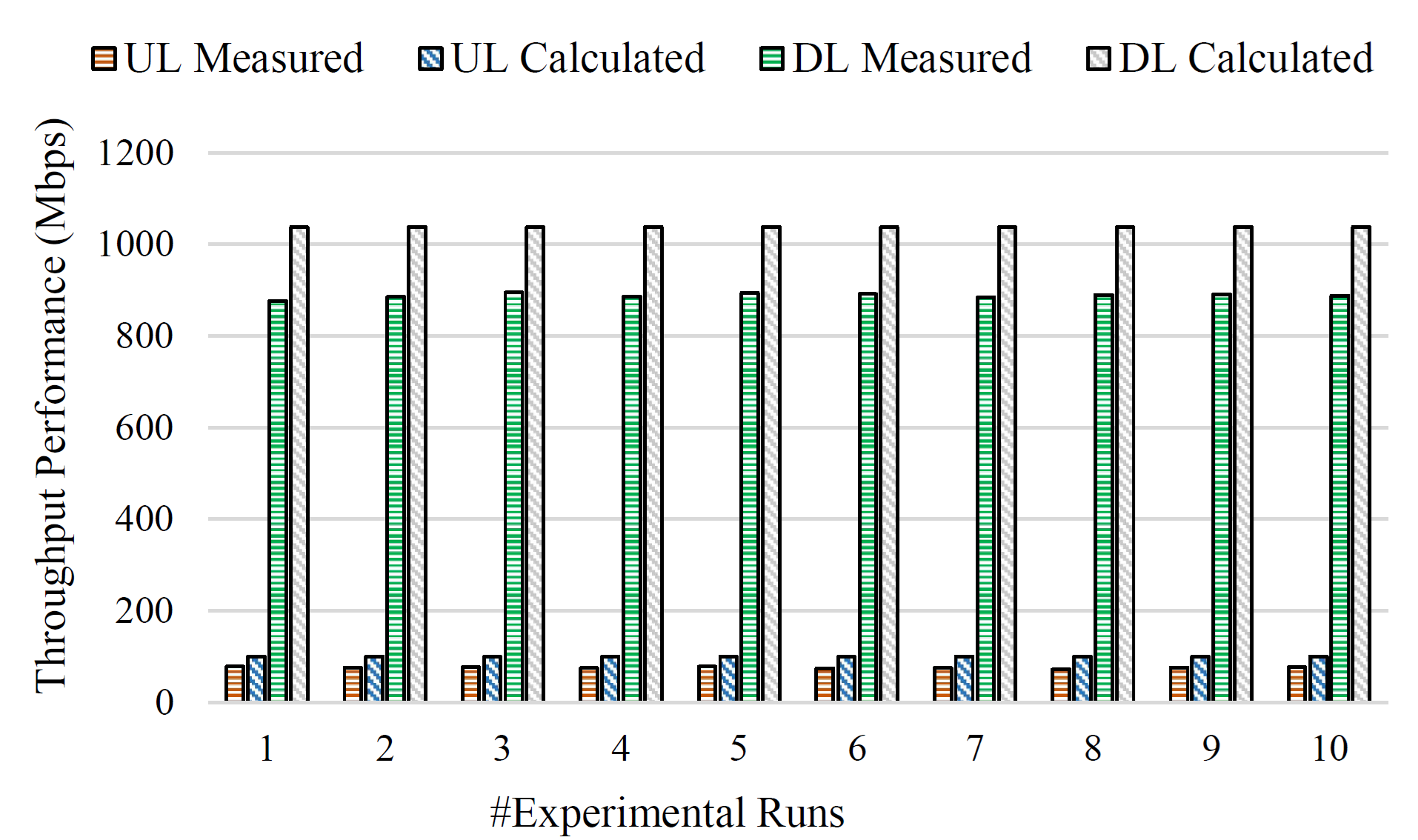}}
\caption{Measured DL and UL throughput (OTA, indoor) for ten experimental runs against reference values calculated based on 3GPP TS 38.306 \cite{3GPPtheory}.}
\label{indoordruid}
\end{figure}

Fig. \ref{indoordruid} shows the OTA throughput performance with commercial 5GC/UE in the indoor lab environment with UE and O-RU being about eight meters apart and with strong presence of LoS between them. The DL throughput experiments used 4T4R MIMO configuration with DDDSUDDSUU frame structure.
For the UL throughput experiments, SISO configuration and DDDDDDDSUU frame structure were used. As can be seen, the average DL and UL throughput performance was shown to be within 86\% and 76\% of the theoretical maximum values, respectively. These promising results confirm the maturity of Open RAN system to support throughput-demanding use cases.

\subsection{Field Trials}
\label{subsec:outdoorresults}
This section presents the results of field trials with the setup described in Section \ref{subsec:outdoorsetup}. The outdoor performance evaluations were run in interference-free radio propagation environment. Initially, site survey was conducted to characterise the radio conditions of the environment based on Synchronisation Signal Reference Signal Received Power (SS-RSRP). Hence, four locations with Excellent (\textit{SS-RSRP$>$-75\,dBm}), Good (\textit{-75\,dBm$\geq$SS-RSRP$>$-90\,dBm}), Fair (\textit{-90\,dBm$\geq$SS-RSRP$>$-105\,dBm}), and Poor (\textit{SS-RSRP$\leq$-105\,dBm}) radio conditions were identified for running the field trials. These SS-RSRP thresholds for various radio conditions were chosen according to O-RAN TIFG test specifications \cite{tifg}. The throughput evaluations were performed following execution of three sets of E2E functional test cases for verifying:\,1)\,UE registration (including PDU establishment) and deregistration (including PDU session release),\,2)\,inter O-CU handover and cell reselection,\,3)\,Stable operation of the system for 60 hours.  

\begin{figure}[t]
\centerline{\includegraphics[scale=0.31]{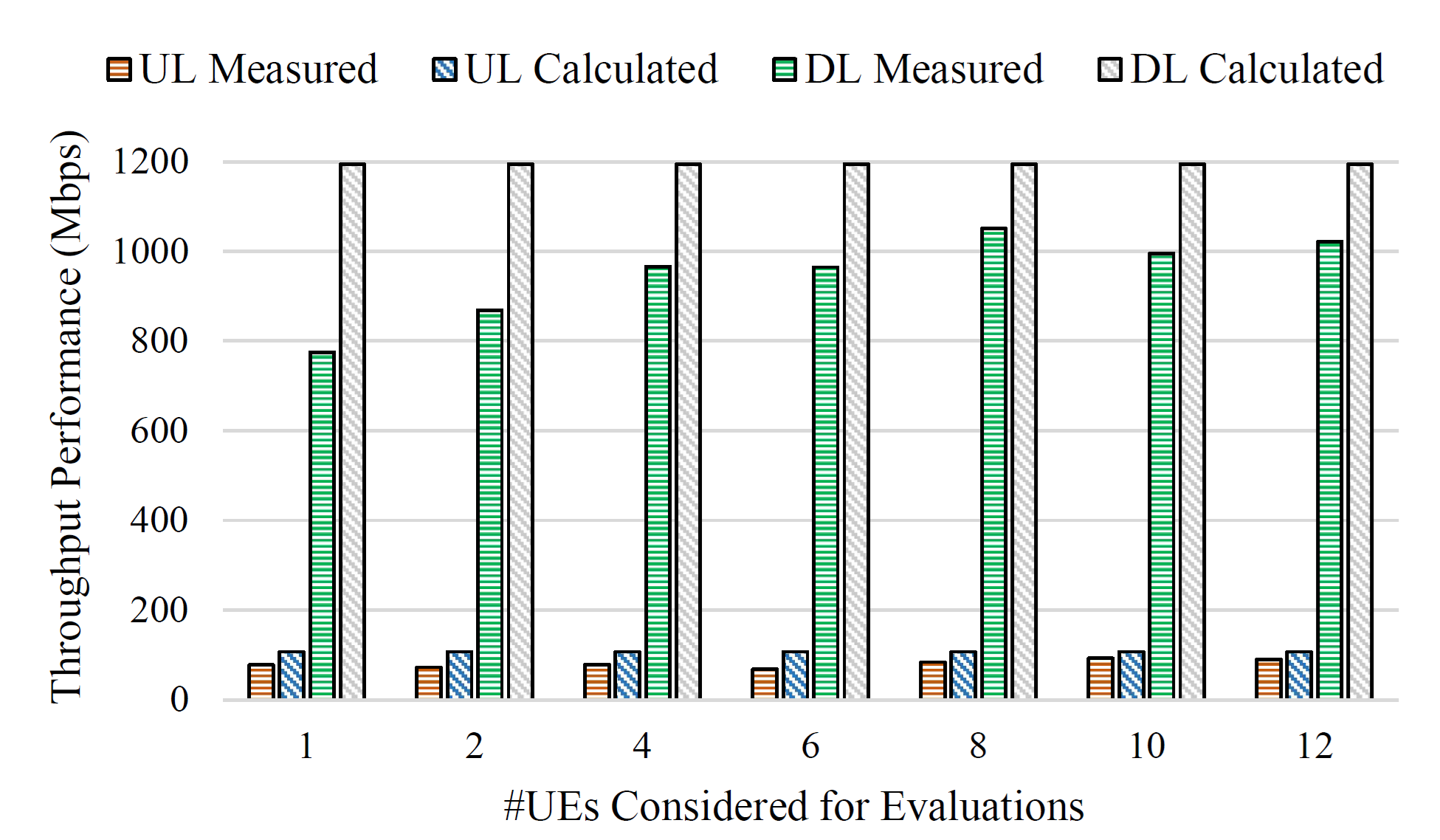}}
\caption{Measured DL and UL throughput (OTA, outdoor) for varying number of UEs against reference values calculated based on 3GPP TS 38.306 \cite{3GPPtheory}.}
\label{outdoor1}
\end{figure}

Fig. \ref{outdoor1} presents the achievable throughput performance for varying number of UEs in Good radio conditions. For these experiments, the frame structure used was DDDSUUDDDD, and DL and UL transmissions were based on 4T4R MIMO and SISO configurations, respectively. As can be seen, the average DL and UL throughput performance was exhibited to be within 80\% and 75\% of the theoretical maximum values. These results confirmed promising performance of the Open RAN systems in propagation environments that have similar characteristics to the MNO networks deployed in outdoor urban environments.     

\begin{figure}[t]
\centerline{\includegraphics[scale=0.18]{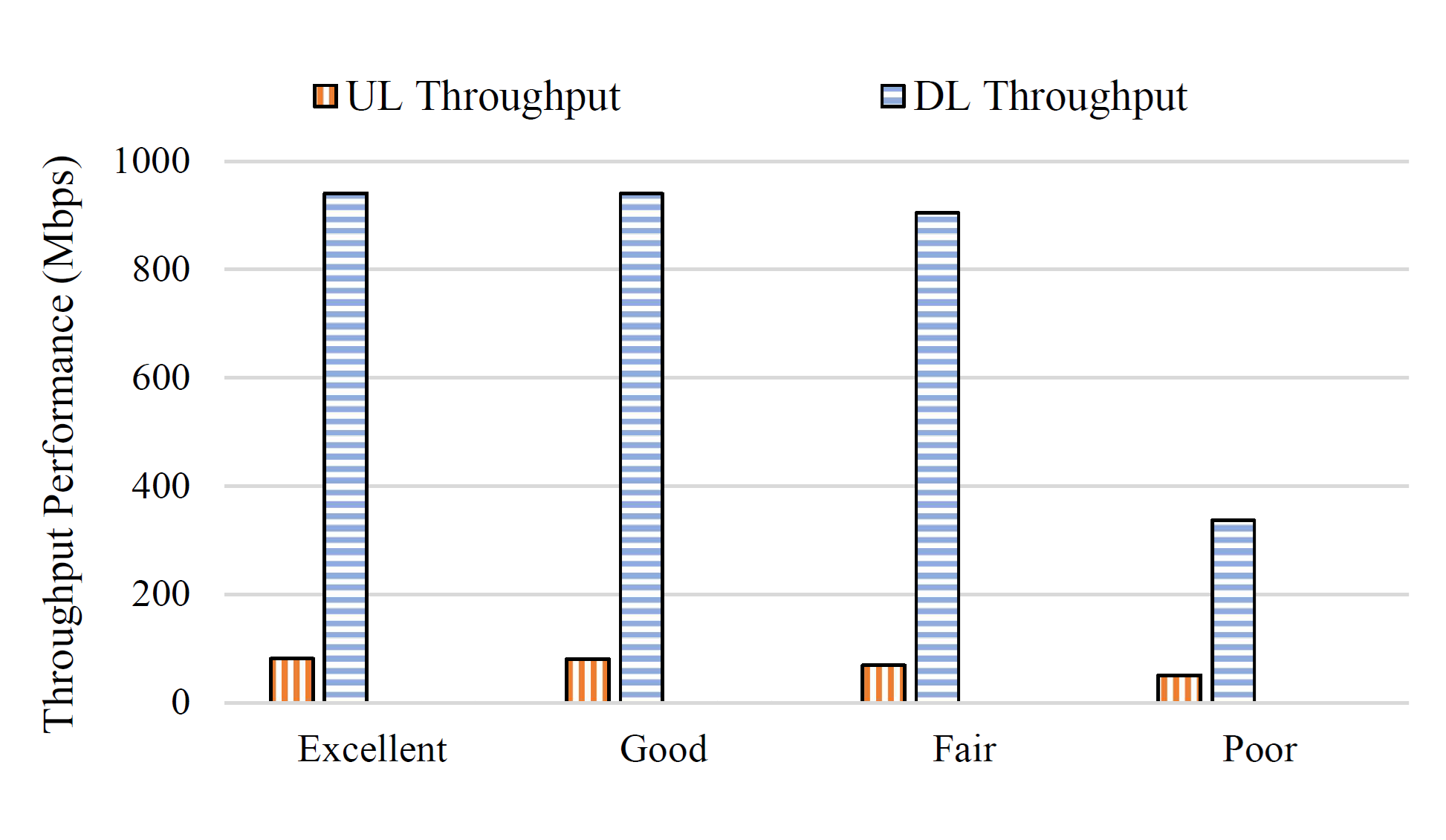}}
\caption{Measured DL and UL throughput (OTA, outdoor) for varying radio conditions: Excellent, Good, Fair, and Poor.}
\label{outdoor2}
\end{figure}

Fig. \ref{outdoor2} depicts the throughput performance of a single UE in varying radio conditions. It is shown that the throughput performance is steady for Excellent and Good channel conditions, and maintains the achievable gains within 78\% and 75\% of the theoretical maximum values for DL and UL, respectively. In contrast, while this system exhibited the same performance with negligible performance loss in Fair radio conditions, the achievable throughput significantly dropped in Poor radio conditions and reached 28\% and 47\% of the theoretical maximum values for DL and UL, respectively. Although the exhibited performance degradation in Poor radio condition was significant, this deterioration was expected and unavoidable. Still, it shows that the system was operational in challenging radio propagation scenario, hence providing coverage to the cell-edge users.

\section{Conclusion}
In this paper, we presented some of the key findings as a result of conducting E2E performance assessment of multi-vendor Open RAN systems integrated within Digital Catapult's commercially neutral testbeds. The performance evaluations were run according to the O-RAN TIFG standard specifications, which enable replication of measurement campaigns across different labs. These findings will enable the ecosystem to make impartial assessment of Open RAN performance.

\end{document}